\documentclass[11pt]{article}

\usepackage[preprint]{acl}

\usepackage{times}
\usepackage{latexsym}
\usepackage{booktabs}
\usepackage[T1]{fontenc}

\usepackage[utf8]{inputenc}

\usepackage{microtype}

\usepackage{inconsolata}

\usepackage{graphicx}

\usepackage{tikz}
\usepackage{graphicx}
\usetikzlibrary{calc}
\title{Look-Ahead Bias and Point-in-Time Modeling  in LLM-Based \\ Financial Forecasting: A Survey}

\author{
  \textbf{Yuetong Wu, Yi Yang} \\
  The Hong Kong University of Science and Technology \\
  \texttt{wuyuetong@ust.hk}, \texttt{imyiyang@ust.hk}
}

\begin{document}
\maketitle
\begin{abstract}
Large language models (LLMs) are increasingly used for financial forecasting and investment analysis, yet historical evaluations are vulnerable to look-ahead bias: information unavailable at the decision time may already be encoded in model parameters. Existing studies investigate this problem across diverse tasks and experimental designs, but their evidence and proposed remedies remain fragmented. To the best of our knowledge, this is the first survey dedicated to systematically organizing the detection and mitigation of  look-ahead bias in financial LLM applications. In this survey, we review three lines of research on  look-ahead bias: point-in-time (PIT) language models, mitigation for existing non-PIT models, and methods for detecting and measuring look-ahead effects. We further distinguish evidence of information availability, forecasting use, and performance impact. Through this framework, we synthesize task-dependent findings and examine trade-offs among temporal validity, model capability, information preservation, and computational cost. Finally, we highlight open questions on task-specific look-ahead bias, trade-offs under point-in-time constraints, and bias measurement and mitigation in non-point-in-time models, providing a structured foundation for more credible financial LLM research.
\end{abstract}

\section{Introduction}
\label{sec:introduction}

Look-ahead bias has long been recognized as a fundamental concern in financial forecasting and investment backtesting \citep{croushore2001realtime,arnott2019backtesting}. Look-ahead bias occurs when financial predictions use information that was unavailable at the time of prediction. To avoid such bias, financial research typically follows the \textbf{point-in-time} (PIT) principle, which requires that historical predictions be generated using only information available at the corresponding decision date. This requirement applies not only to the input data but also to the broader modeling process, including data preprocessing, model estimation, and model selection \citep{gu2020empirical}. Adhering to these temporal information boundaries is essential for evaluating whether a forecasting strategy could have been implemented in practice.

\begin{figure}[t]
    \centering
    \includegraphics[width=\columnwidth]
        {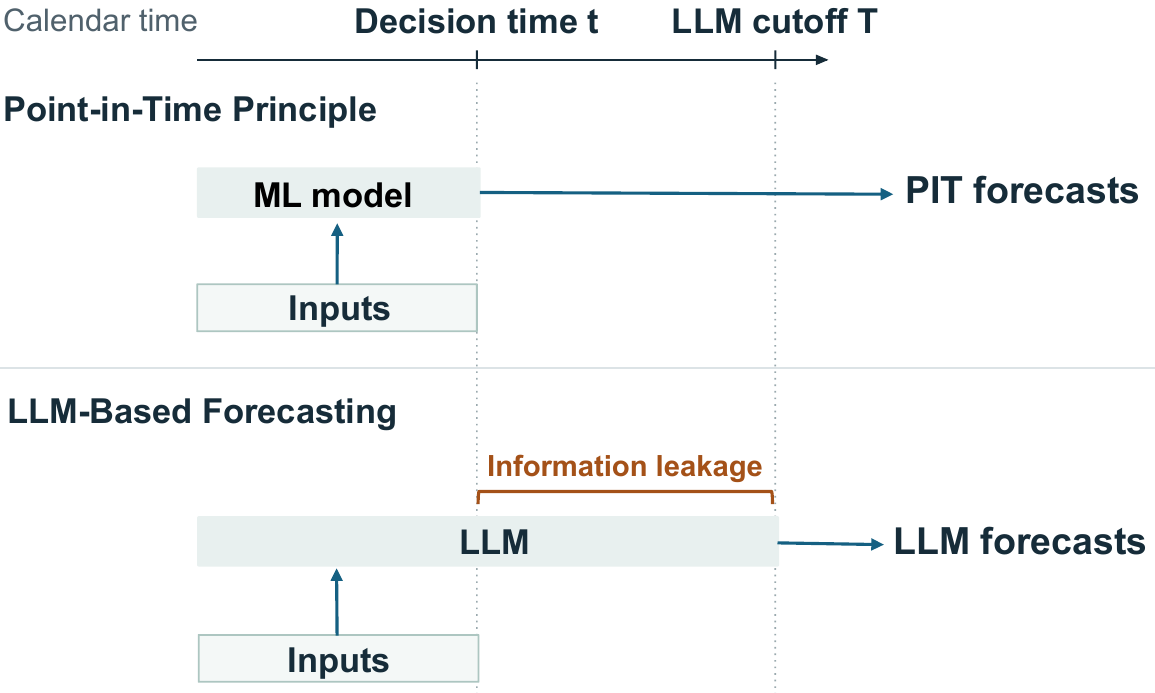}
    \caption{Illustration of  look-ahead bias in LLM-based financial forecasting.     Under the point-in-time (PIT) principle, only information available at decision time $t$ can be used for prediction. However, even when model inputs satisfy this constraint, an LLM trained on data up to a later cutoff $T$ may have learned future events and outcomes. Such information leakage can influence its historical predictions, introducing potential look-ahead bias.}
    \label{fig:lookahead}
\end{figure}
The growing adoption of large language models (LLMs) in financial research introduces new challenges to this established principle. LLMs are increasingly used to analyze financial news, corporate disclosures, earnings calls, and other textual information for forecasting and investment decisions \citep{yang2023fingpt}. Unlike conventional prediction models trained on explicitly defined historical datasets, general-purpose LLMs are pretrained on large and often incompletely documented corpora spanning multiple time periods. Consequently, even when the financial documents supplied to an LLM are restricted to information available at a historical decision date, the model may have already encountered the future information during training \citep{sarkar2024lookahead}, as illustrated in Figure~\ref{fig:lookahead}. For example, when predicting a healthcare company's future performance using news from 2019, an LLM pre-trained on data through 2025 may already know about the COVID-19 pandemic and its subsequent impact on the company. In short,  LLM-based financial predictions and backtesting can easily violate the PIT principle \citep{sarkar2024lookahead,lopezlira2025memorization}.

\begin{table*}[t]
\centering
\small
\begin{tabular}{p{0.30\textwidth} p{0.62\textwidth}}
\toprule
\textbf{Section} & \textbf{Key Question} \\
\midrule

\textbf{3. Point-in-Time Language Models}
& Can we build LLMs that don't know the future? \\

\addlinespace

\textbf{4. Mitigation Strategies}
& We still want to use today's powerful LLMs. What can we do? \\

\addlinespace

\textbf{5. Detection and Measurement}
& How do we know if an LLM is using future information in its predictions? \\

\addlinespace

\textbf{6. Discussion and Future  Directions}
& What are the key open questions and future research directions? \\

\bottomrule
\end{tabular}
\caption{Overview of the survey.}
\label{tab:survey_overview}
\end{table*}

An approach to addressing this problem is to construct point-in-time language models trained exclusively on information available before each historical decision date \citep{drinkall2024timemachine,rahimikia2024revisiting,he2025chronologically}. However, this approach requires training multiple models for different historical periods. More importantly, the limited availability of historical training data, particularly for earlier periods, makes it difficult to train models with capabilities comparable to modern general-purpose LLMs. This also limits the usefulness of point-in-time  models for long-horizon  backtesting. Existing evidence on financial prediction performance is mixed: while some studies find that point-in-time  models achieve comparable performance \citep{he2025chronologically}, others show that point-in-time  models underperform their non-point-in-time  counterparts in  specific financial prediction tasks \citep{levy2026caution}.

Rather than training point-in-time language models, a growing literature explores ways to mitigate look-ahead bias in existing non-PIT LLMs. Input-side approaches, such as anonymizing company identifiers (e.g., company names or stock tickers) or modifying contextual information, attempt to prevent models from recognizing historical events and retrieving associated future knowledge \citep{glasserman2023assessing,engelberg2025entity}. Other approaches intervene during inference through prompting, decoding adjustments, or modifications to internal representations, while output-side methods attempt to identify and filter potentially contaminated predictions \citep{li2026fincad,merchant2026forecasting,roy2026memguard}. These approaches differ in their effectiveness, and some may result in the loss of useful financial information. For example, anonymization may reduce the influence of future knowledge but also remove legitimate predictive signals \citep{wu2025anonymization}. More fundamentally, even if these methods successfully reduce the influence of future information, the underlying LLMs remain trained on data beyond the historical decision date and therefore do not satisfy the PIT principle. Section~\ref{sec:mitigation} provides a detailed review of these approaches, including their effectiveness and limitations.

Beyond mitigation, another line of research focuses on detecting and measuring look-ahead bias in financial LLM applications. Some studies examine whether LLMs can recall historical financial outcomes that were unavailable at the time of prediction \citep{lopezlira2025memorization,didisheim2025ai}. Others investigate whether LLM-generated forecasts contain references to future events, compare predictive performance before and after model training cutoffs, or evaluate models trained with different temporal information boundaries \citep{sarkar2024lookahead,li2025profit,levy2026caution}. These approaches provide different types of evidence about look-ahead bias. In particular, a model's ability to recall future information does not necessarily mean that it uses such information in its predictions, nor does the use of future information necessarily improve predictive performance. Section~\ref{sec:detection} reviews these approaches and discusses what they can reveal about the presence and impact of look-ahead bias.

Despite growing attention to look-ahead bias in financial LLM applications, existing research remains scattered across finance, economics, and natural language processing. While existing surveys have broadly reviewed financial LLM applications and evaluation challenges \citep{fu2025newquant,dong2025agents,kong2026evaluating}, a focused review of look-ahead bias and the approaches to addressing it is still lacking. This survey fills this gap by systematically reviewing point-in-time language models, mitigation, detection, and measurement, along with their applications in financial forecasting and investment decision-making. Table~\ref{tab:survey_overview} provides an overview of the survey. Our goal is to help both financial practitioners and academic researchers better understand look-ahead bias in financial LLM applications and the available approaches to addressing it.

\section{LLM-Based Financial Forecasting and Backtesting}
\label{sec:financial_backtesting}

Historical backtesting plays a central role in evaluating financial forecasting models and investment strategies. For example, a stock-return prediction model generates forecasts for historical dates, which can then be used to construct investment portfolios. The resulting performance is evaluated using realized portfolio returns, Sharpe ratios, and other financial metrics \citep{gu2020empirical}. Rigorous backtesting protocols are essential to minimize potential biases and ensure reliable performance evaluation \citep{bailey2014deflated}.

With their strong language understanding capabilities, large language models (LLMs) are increasingly used to analyze financial text, such as news articles, earnings calls, and corporate disclosures, and extract signals for financial prediction. Existing applications generally follow two approaches: embedding-based forecasting and direct prediction or signal generation.

\paragraph{Embedding-based Forecasting.}
In this approach, a language model converts financial text into numerical embeddings, which are then used by a separate predictive model, such as linear regression or a neural network, to forecast financial outcomes. For example, \citet{he2025chronologically} use ChronoBERT and ChronoGPT to extract embeddings from financial news and train a regression model to predict next-day stock returns. The predictions are then used to construct investment portfolios. Similarly, \citet{rahimikia2024revisiting} use FinText models to generate financial text embeddings for return prediction and portfolio construction.

\paragraph{Direct Prediction and Signal Generation.}
Alternatively, LLMs can directly generate financial predictions or trading signals from textual or numerical inputs. For example, \citet{lopezlira2026chatgpt} use ChatGPT to assess whether financial news headlines are positive, negative, or neutral for stock prices, and evaluate the resulting signals against subsequent stock returns. \citet{glasserman2023assessing} similarly examine trading strategies based on sentiment signals extracted from financial news using GPT.
More complex applications use LLM-based agents to retrieve information, analyze financial data, and make trading decisions through multiple steps. \citet{li2025profit} examine the historical trading performance of such agents.

Across these applications, LLMs and LLM-based agents are increasingly used for financial forecasting and backtesting. However, while some studies explicitly account for the PIT principle, others use pretrained LLMs without fully controlling for look-ahead bias.

\section{Point-in-Time Language Models}
\label{sec:pit_models}

\begin{table*}[t]
\centering
\footnotesize
\begin{tabular}{p{0.16\textwidth} p{0.17\textwidth}
                p{0.13\textwidth} p{0.24\textwidth}
                p{0.22\textwidth}}
\hline
\textbf{Model} &
\textbf{Architecture} &
\textbf{PIT Cutoffs} &
\textbf{Pretraining Data} &
\textbf{PIT Post-training} \\
\hline

StoriesLM \citep{sarkar2024storieslm}
& BERT-style
& 1900--1963
& Historical American newspapers
& -- \\

TiMaGPT \citep{drinkall2024timemachine}
& GPT-2
& Multiple cutoffs
& Historical news and Wikipedia
& -- \\

FinText \citep{rahimikia2024revisiting}
& RoBERTa (51M / 125M)
& 2007--2023
& Financial news, filings, corporate events, and other financial text
& -- \\

ChronoBERT / ChronoGPT
\citep{he2025chronologically,he2025instruction}
& BERT (149M) / GPT (1.55B)
& 1999--2024
& Historical web, news, and scientific text
& ChronoGPT instruction tuning \\

DatedGPT \citep{yan2026datedgpt}
& Decoder-only (1.3B)
& 2013--2024
& Temporally filtered general-domain text
& DatedInstruct \\

PIT-4B \citep{kelly2026scaling}
& Decoder-only (up to 4B)
& 2013--2024 (monthly)
& Chronologically filtered text
& Instruction tuning \\

PALM \citep{lee2026palm}
& PIT base model + LoRA
& Time-aligned
& Additional historical financial text
& LoRA adaptation \\

\hline
\end{tabular}
\caption{Overview of PIT language models and their training approaches.
PIT cutoffs refer to the historical knowledge boundaries of the models,
rather than the full time span of their training corpora.}
\label{tab:pit_models}
\end{table*}

A direct way to prevent  look-ahead bias is to construct point-in-time language models trained only on information available before a specified historical cutoff. Unlike general-purpose LLMs trained on temporally unrestricted corpora, PIT models explicitly control the information available during training. For example, a PIT model trained only on data available before 2020 can be used to make historical predictions for 2020 without introducing future information through pretraining. This section reviews how PIT models are constructed, how temporal consistency is maintained during training, and how their predictive performance compares with that of temporally unrestricted models.

\subsection{Constructing PIT Language Models}
\label{sec:pit_construction}

This section reviews existing PIT language models, with an emphasis on their applications in financial research. We summarize their architectures, historical coverage, and training data in Table~\ref{tab:pit_models}.

\paragraph{PIT Pretraining.}
\citet{sarkar2024storieslm} develops StoriesLM using historical American newspapers from 1900 to 1963, progressively training models as new yearly data become available. \citet{drinkall2024timemachine} introduce Time Machine GPT (TiMaGPT), a GPT-2-based model family trained on historical news and Wikipedia data.

\citet{rahimikia2024revisiting} develop FinText, a family of RoBERTa-based language models with 51M and 125M parameters, pretrained on historical financial and business text, including news, corporate filings, and event transcripts, with annual knowledge cutoffs from 2007 to 2023. \citet{he2025chronologically} introduce ChronoBERT and ChronoGPT, based on BERT-style and GPT-style architectures with 149M and 1.55B parameters, respectively. Both model families provide annual checkpoints from 1999 to 2024, trained on chronologically filtered general-domain text, including web content, news, and scientific publications.

\citet{yan2026datedgpt} introduce DatedGPT, a family of twelve 1.3B-parameter language models trained from scratch on approximately 100 billion tokens each, with annual knowledge cutoffs from 2013 to 2024. \citet{kelly2026scaling} extend PIT pretraining to larger models with up to 4B parameters and monthly checkpoints from 2013 to 2024, using chronologically filtered text.

\paragraph{PIT Post-training and Adaptation.}
Beyond pretraining, PIT models can be further trained to improve their capabilities or incorporate newly available information. However, fine-tuning alone cannot make a non-PIT base model PIT-compliant. Both the base model and the additional training data must respect the historical information boundary.

\citet{he2025instruction} develop instruction-tuned versions of ChronoGPT using temporally restricted training data. Similarly, \citet{yan2026datedgpt} introduce DatedInstruct, an instruction-tuning dataset constructed from historical documents corresponding to each DatedGPT cutoff year. The resulting DatedGPT-instruct models improve instruction-following capabilities while preserving the temporal restrictions of their base models.

\citet{lee2026palm} propose PALM, which freezes an existing PIT model and trains a low-rank adapter using additional financial text available before the decision date. This allows a historical model to incorporate newly available information without retraining its full parameters.

\subsection{Predictive Performance of PIT Models}
\label{sec:pit_performance}

An important question is whether PIT models can achieve predictive performance comparable to non-PIT models. Although PIT models have access to less training data, particularly for earlier historical periods, existing studies report mixed findings.

Several studies find that PIT models achieve competitive financial prediction performance. \citet{he2025chronologically} compare ChronoBERT and ChronoGPT with larger, temporally unrestricted language models in news-based stock return prediction. They find that PIT models achieve portfolio Sharpe ratios comparable to those of a substantially larger Llama model. Similarly, \citet{rahimikia2024revisiting} evaluate FinText models on financial text classification and portfolio construction. They find that exposure to future training data changes text representations but does not consistently improve classification accuracy or portfolio performance. \citet{kelly2026scaling} further show that scaling PIT models narrows their performance gap with unrestricted models on general language benchmarks, while producing competitive results in financial portfolio applications. \citet{chen2026future} find that financial time-series foundation models trained with future information can even perform worse than their PIT counterparts in forecast accuracy and economic value.

In contrast, other studies find performance advantages from using non-PIT models. \citet{levy2026caution} shows that embeddings from models exposed to future information improve earnings prediction accuracy by approximately 5 percentage points. Similarly, \citet{yan2026datedgpt} find a significant look-ahead premium in news-based stock return prediction when models are trained on data covering the outcome period.

Overall, existing evidence is mixed, likely due to differences in prediction tasks, experimental settings, financial input data, and the language models used. Nevertheless, PIT models offer a principled approach to historical backtesting.

\subsection{Limitations of PIT Models}
\label{sec:pit_limitations}

Despite their advantages for historical backtesting, PIT language models face several practical limitations.

First, historical training data are limited, especially for earlier periods. For example, \citet{he2025chronologically} report only 7 billion unique tokens available for training their 1999 models, requiring repeated training over multiple epochs. ChronoBERT's GLUE score plateaus at around 85, below that of ModernBERT, a more recent and unrestricted BERT-based model trained on a larger corpus \citep{warner2025modernbert}. This comparison suggests that limited historical data may constrain PIT model capabilities.

Second, historical backtesting requires multiple PIT models with different knowledge cutoffs. For example, evaluating a strategy over 20 years may require a separate model for each year or a series of periodically updated models. Although continued pretraining and lightweight adaptation can reduce the need to train every model from scratch, constructing and maintaining these models remains challenging \citep{kelly2026scaling,lee2026palm}.

Third, PIT models must maintain their historical knowledge cutoffs throughout the training process, including instruction tuning and domain adaptation. This requires reliable publication dates and careful filtering of training data, which can be difficult for large text corpora.

These limitations make it challenging to use PIT models for financial applications requiring the capabilities of modern general-purpose LLMs. Consequently, researchers have explored alternative approaches to mitigating look-ahead bias in existing pretrained LLMs, as discussed in Section~\ref{sec:mitigation}.

\section{Mitigation Strategies for Non-PIT LLMs}
\label{sec:mitigation}

While PIT models provide a principled approach to historical backtesting, researchers may still wish to use existing pretrained and non-PIT LLMs for their stronger capabilities. A growing literature therefore explores methods to reduce the influence of future information without rebuilding PIT models from scratch. These methods intervene at different stages of the prediction process, including input preparation, model inference, additional training, and output selection. This section reviews their approaches, empirical findings, and limitations.

\subsection{Input-Side Mitigation}
\label{sec:input_mitigation}

Input-side methods modify financial texts before they are provided to an LLM. The goal is to prevent the model from identifying specific companies or historical events and recalling their subsequent stock prices or other financial outcomes learned during training.

A common approach is \textit{anonymization}, which replaces company names, stock tickers, and other identifying information with generic labels. 
For example, a headline stating ``\textit{Apple reports record iPhone sales.}'' could be rewritten as ``\textit{A technology company reports record smartphone sales.}'' \citet{glasserman2023assessing} compare GPT-based sentiment signals extracted from original and anonymized financial news headlines. They find that anonymization improves in-sample trading performance, suggesting that removing company-specific background knowledge can reduce distractions that otherwise weaken sentiment extraction.  

\citet{zhu2026knowing} apply stock- and date-masking throughout an LLM-based trading environment, including prompts and tool interactions. They find that masking changes trading decisions and shifts the model's explanations toward the provided market information. Similarly, \citet{jeon2026blindtrade} use anonymization in a multi-agent portfolio construction framework by removing company names and stock tickers. Their results suggest that useful trading signals can remain after company identities are hidden.

Simple name replacement may be insufficient because an LLM can still recognize a company from its products, financial figures, or other contextual details. To address this problem, \citet{engelberg2025entity} propose \textit{Entity Neutering}, which uses LLM agents to iteratively mask identifying information and paraphrase financial text until another LLM can no longer identify the company. Across more than 500,000 financial news articles, firm identification after neutering falls to approximately chance levels. Among articles for which the firm remains unidentified, sentiment classifications from the original and neutered texts agree more than 95\% of the time and show similar return predictability.

Related studies apply stronger anonymization to other financial tasks. \citet{schreiter2026regression} examine M\&A announcement return prediction and remove company identifiers, detailed contextual information, and identifying numerical values. Stronger anonymization reduces deal identification accuracy from 85.7\% to 24.1\%, while prediction accuracy declines only slightly, from 64.4\% to 63.7\%. 

However, anonymization can also remove information that is genuinely useful for financial prediction. \citet{wu2025anonymization} examine this trade-off using earnings call transcripts. They find that anonymization weakens economically meaningful signals, especially when numerical information and company-specific details are removed. In their setting, the information loss from anonymization can be more substantial than the effects of look-ahead bias.

Overall, input-side methods are relatively easy to apply to existing LLMs, including proprietary models accessed through APIs. The main challenge is to prevent LLMs from recognizing historical events and recalling future outcomes, while preserving financial information useful for forecasting.

\subsection{Inference-Time Mitigation}
\label{sec:inference_mitigation}

Inference-time methods attempt to reduce the use of future knowledge when an LLM generates predictions. Unlike input-side methods, they intervene in the model's generation process rather than  modifying the  inputs.

\paragraph{Prompting.}
The simplest approach is to instruct an LLM to make predictions as if it were operating at an earlier date. For example, a prompt may ask the model to ignore any information released after a specific date. \citet{cao2025peers} use a similar approach, prompting Google Bard to identify historical peer firms based on information available in a specified year. However, such instructions do not reliably prevent the use of future knowledge. \citet{gao2025rewind} find that prompting can reduce direct recall of future facts, but may fail to prevent models from using such knowledge indirectly in their predictions. This suggests that prompting alone is insufficient to ensure PIT compliance.

\paragraph{Activation Steering.}
Another approach modifies the model's internal representations. \citet{merchant2026forecasting} use sparse autoencoders to identify features associated with temporal reasoning and look-ahead bias. They find that strengthening time-awareness features reduces look-ahead bias in M\&A and pharmaceutical forecasting, while directly intervening on features associated with look-ahead bias shows little effect.

\paragraph{Decoding Interventions.}
Other methods modify the probabilities assigned to generated tokens. This builds on contrastive decoding methods such as Context-Aware Decoding \citep{shi-etal-2024-trusting}, which adjusts model outputs by comparing predictions with and without input context.
\citet{merchant2025solution} propose an inference-time approach that adjusts the output probabilities of an LLM using two smaller auxiliary models, one emphasizing information to suppress and the other emphasizing information to retain. Their subsequent work develops Divergence Decoding, which extends this approach to targeted knowledge removal \citep{merchant2026divergence}.

For financial backtesting, \citet{li2026fincad} propose FinCAD, which adjusts an LLM's output probabilities to reduce the influence of memorized future stock returns. For example, when predicting NVIDIA's stock movement on a historical date, FinCAD first uses a separate prompt to elicit the model's memory of the stock's realized returns. It then reduces the influence of this memory when generating predictions based on historical financial information. The adjustment strength varies across stocks and dates, depending on the estimated degree of memorization. Across five LLMs and five large-cap stocks, FinCAD substantially reduces in-sample backtesting performance for some models while largely preserving post-cutoff performance. These findings also suggest that part of the apparent historical performance may be driven by future information learned during pretraining.

\paragraph{Time-Aware Retrieval and Verification.}
\citet{zhang2026leaks} introduce TimeSPEC, which combines retrieval-augmented generation (RAG) with temporal filtering and claim-level verification. The method retrieves only information available before the historical decision date and checks whether generated claims contain future information. If violations are detected, the model regenerates its predictions. Their experiments show that this approach reduces temporal leakage, although it may also reduce measured predictive performance.

\subsection{Training-Based Mitigation}
\label{sec:training_mitigation}

Training-based mitigation aims to teach existing LLMs to respect historical information boundaries without retraining them from scratch. Rather than removing future knowledge from model parameters, it trains models to avoid using such knowledge when making historical predictions.

\citet{zhang2026tempo} propose TEMPO, which uses reinforcement learning to encourage temporally valid reasoning. The method first penalizes predictions containing post-cutoff information and then optimizes prediction performance using temporally valid evidence. Across the evaluated forecasting tasks, TEMPO reduces measured leakage rates from approximately 2--13\% to 0.6--3.7\%, while maintaining or improving predictive performance.

\subsection{Output-Side Mitigation}
\label{sec:output_mitigation}

Output-side methods attempt to identify and exclude potentially contaminated predictions after they have been generated.

\citet{roy2026memguard} evaluate whether potentially contaminated trading signals can be identified and filtered using a composite score based on membership inference and temporal proximity, as well as a separate cross-model disagreement measure. After within-model normalization, membership inference scores have near-chance discrimination. With transaction costs applied symmetrically, none of the filtering variants improves risk-adjusted performance relative to the unfiltered ensemble. These findings illustrate the difficulty of identifying whether memorized outcomes influenced individual trading signals.

\subsection{Summary and Limitations}
\label{sec:mitigation_limitations}

Existing mitigation methods provide several ways to reduce look-ahead effects while retaining pretrained general-purpose LLMs. Input-side methods are relatively accessible but may remove useful financial information. Inference-time methods can target future knowledge more directly, but some require access to internal model components. Training-based methods aim to improve LLMs' time-aware reasoning, while output-side methods attempt to exclude potentially contaminated predictions.

Overall, existing mitigation methods still face substantial limitations. First, determining whether an LLM's predictions rely on memorized information or its general reasoning capabilities remains an open challenge in LLM research \citep{magar-schwartz-2022-data,xiong2025memorization}. Second, even when mitigation methods reduce observable look-ahead effects, the underlying LLMs may still contain future information learned during training.

This  raises an important question: how can researchers determine whether future information is accessible to an LLM, whether it influences predictions, and how much it affects financial performance? We review existing detection and measurement approaches in Section~\ref{sec:detection}.

\section{Detection and Measurement of Look-Ahead Bias}
\label{sec:detection}

Even when an LLM has been trained on future information, it remains unclear whether and how that information affects its financial predictions. Researchers have developed various methods to detect potential look-ahead bias and measure its impact. These methods range from the model's ability to recall historical outcomes to the effects of future information on forecasting performance.

\subsection{Direct Recall Probing}
\label{sec:recall_detection}

A straightforward approach is to ask an LLM to recall historical financial outcomes without providing the information needed to predict them. For example, researchers may ask an LLM for Apple's stock return in a particular month of 2020, without supplying historical market data. The model's response can then be compared with the actual return to measure recall accuracy.

\citet{lopezlira2025memorization} examine whether LLMs can recall historical stock prices, market indices, and macroeconomic indicators. They evaluate recall by comparing generated numerical values with actual historical outcomes and find that models can reproduce some values exactly. Similarly, \citet{didisheim2025ai} measure memorization-driven predictability by asking LLMs to recall historical stock returns without contextual information. They find that this predictability is stronger for market indices, lower-frequency observations, and larger models.

Other studies examine which financial information is more likely to be recalled. \citet{shah2025beyond} investigate historical company revenues and find that recall accuracy is higher for prominent companies and recent periods. \citet{crane2025totalrecall} evaluate numerical recall errors and the accuracy of historical data release dates. They find that LLMs often confuse initially released macroeconomic values with later revisions and may incorrectly assume that economic data were available before their actual release dates.

\citet{qian2026findendro} introduce FinDendro, a benchmark of 2,226 dated financial and macroeconomic facts, to examine whether LLMs can accurately report their own historical knowledge. They find that models often underestimate what they know. For example, GPT-5 correctly answers 76\% of the tested facts but claims to know only 38\%. Moreover, specifying a historical date reduces the model's claims of prior knowledge without reducing its actual accuracy. These findings suggest that model self-reports and temporal prompting cannot reliably establish whether future information is accessible to an LLM.

More recent approaches introduce additional controls to measure memorization. \citet{kotawala2026numleak} compares the probabilities assigned to correct historical values and alternative numerical answers. They find that models may assign higher probabilities to correct values even when they fail to generate them directly.

Overall, direct recall probing provides measurable evidence of access to future financial information, such as recall accuracy and numerical prediction errors. It can also be applied to black-box models. However, successful recall does not necessarily mean that the information is used in financial predictions or improves predictive performance. For example, \citet{kathiravelu2026memorized} finds that accurate recall of historical financial fundamentals does not necessarily translate into better forecasting or trading performance.

\subsection{Examining Forecast Outputs}
\label{sec:output_detection}

Another approach examines whether future information appears in an LLM's financial predictions or explanations. Unlike direct recall probing, these methods evaluate the model's outputs in the forecasting task itself.

\citet{sarkar2024lookahead} ask an LLM to predict company risks using earnings calls recorded before the COVID-19 pandemic. They find that the generated forecasts explicitly mention COVID-19 and related developments that were unknown at the historical prediction dates. This provides direct evidence that future information can appear in historical forecasts.

Related studies examine whether historical forecasts mention future corporate events. \citet{merchant2025solution} study acquisition predictions, where an LLM may identify acquisition targets before the transactions were publicly announced. \citet{merchant2026forecasting} examine pharmaceutical forecasts involving drugs and corporate developments that were not yet known at the prediction dates. These studies identify look-ahead effects by checking whether generated predictions contain information unavailable at the specified historical dates.

More systematic methods quantify the amount of future information appearing in generated forecasts. \citet{liu2026exante} introduce ExAnte, which measures temporal leakage using a leakage rate. For text generation, the metric measures the proportion of generated claims that refer to post-cutoff information. For stock prediction, the benchmark flags forecasts that are unusually close to realized future prices. The authors also evaluate prediction quality to distinguish temporal leakage from poor or uninformative responses.

Beyond counting leaked information, \citet{zhang2026leaks} propose Shapley-DCLR, which measures how much future information contributes to a model's generated prediction rationale. The method first divides the explanation into individual claims and checks whether each claim was available before the historical cutoff. It then uses Shapley values to estimate each claim's contribution to the prediction. The resulting metric measures the share of decision-relevant reasoning associated with future information.

\subsection{Measuring Effects on Financial Predictive Performance}
\label{sec:performance_detection}
While the previous methods examine whether future information is accessible to LLMs or appears in their predictions, performance comparisons focus directly on its impact on financial forecasting: Does future information improve financial predictive performance, and by how much?

\paragraph{Pre- and Post-Cutoff Comparisons.}
A common approach compares an LLM's performance before and after its reported training cutoff. For example, an LLM trained through 2023 may have encountered outcomes from 2020 but not those from 2025. The difference in prediction accuracy or portfolio performance between these periods can serve as an indicator of potential look-ahead bias.

\citet{li2025profit} compare the returns and Sharpe ratios of LLM-based trading agents across pre- and post-cutoff periods. They find that backtesting performance declines substantially after the training cutoff. Similarly, \citet{liang2024look} compares forecast accuracy across historical periods and reports higher accuracy before the cutoff, although the differences vary across financial targets.

\citet{benhenda2026look} introduces Look-Ahead-Bench, which measures the change in a model's investment performance across two periods using \textit{alpha decay}. Alpha is defined as the model's return minus the buy-and-hold benchmark return in each period, and alpha decay is the difference between post-cutoff and pre-cutoff alpha. The evaluated standard LLMs exhibit substantially negative alpha decay, while the tested PIT models show more stable performance.

However, performance differences across periods do not necessarily result from look-ahead bias. Market conditions, forecasting difficulty, and knowledge recency can also affect performance. \citet{zhang2026temporal} show that even models evaluated entirely on post-cutoff outcomes can exhibit apparent pre- and post-cutoff performance gaps. They propose two approaches to obtain more reliable measurements: comparisons around a known training cutoff and matched uncontaminated controls. 

\paragraph{PIT and Non-PIT Model Comparisons.}
Another approach compares models trained with different historical knowledge cutoffs on the same financial prediction task. This allows researchers to measure the performance gap while holding the evaluation period fixed.

As discussed in Section~\ref{sec:pit_performance}, \citet{he2025chronologically} and \citet{rahimikia2024revisiting} find comparable prediction accuracy or portfolio Sharpe ratios between PIT and non-PIT models in their evaluated tasks. In contrast, \citet{levy2026caution} finds that exposure to later training information improves earnings prediction accuracy by approximately 5 percentage points. \citet{yan2026datedgpt} report a significant look-ahead premium in news-based stock return prediction.

\paragraph{Recall-Based Statistical Detection.}

\citet{gao2025detecting} introduce Lookahead Propensity (LAP), which uses model output probabilities to probe potential exposure to historical outcomes, similar  to membership inference \citep{shokri2017membership}. Given only a company and a historical date, the LLM is asked whether the stock price went up, down, or is unknown. LAP is calculated as the sum of the probabilities assigned to ``up'' and ``down'', measuring the model's tendency to provide a directional answer rather than abstain. The authors then use a regression interaction term to test whether higher LAP is associated with stronger financial predictive power.

\subsection{Intervention-Based Detection}
\label{sec:intervention_detection}

Intervention-based methods measure how financial predictions change when information that may trigger historical memory is modified. Common interventions include masking company identities, changing dates, perturbing financial figures, or deliberately providing future outcomes. Their effects can be measured through changes in predictions, forecast accuracy, or portfolio performance.

\citet{levy2026caution} perturbs numerical values in historical financial statements and compares earnings prediction accuracy before and after the changes. They find that small numerical perturbations substantially reduce the accuracy of commercial LLMs. In contrast, gradient-boosted decision trees (GBDTs), trained using rolling historical windows to avoid look-ahead bias, are much less affected. This suggests that LLMs may rely on recognizable historical financial figures rather than general predictive patterns.

Other studies modify company identities or dates. \citet{glasserman2023assessing} compare sentiment signals and trading performance before and after anonymizing company names in financial news. \citet{zhu2026knowing} mask stock identifiers and dates in trading agents and examine changes in trading decisions and explanations. \citet{eliseev2026fake} introduce fake-date tests for macroeconomic forecasting. They compare predictions generated under different stated forecast dates while holding the economic inputs fixed. The resulting changes are used to test temporal consistency, and the evaluated models fail the authors' proposed checks.

\section{Discussion and Future  Directions}
\label{sec:discussion}
Existing studies report mixed findings on how future training information affects financial prediction performance. This section discusses three open research questions.

\subsection{How Does Look-Ahead Bias Vary Across Financial Tasks and LLM Applications?}

Existing evidence suggests that look-ahead bias is highly dependent on the financial task. Studies of historical macroeconomic indicators and stock prices find that LLMs can recall realized numerical outcomes, particularly for prominent assets and lower-frequency observations \citep{lopezlira2025memorization,didisheim2025ai,crane2025totalrecall}. In contrast, \citet{he2025chronologically} find limited performance differences between PIT and non-PIT models in news-based stock return prediction.

These differences raise an important question: which financial tasks are most vulnerable to look-ahead bias? Historical outcomes such as GDP releases, annual earnings, and major corporate events may be widely documented in training corpora, while daily stock returns are less likely to be explicitly discussed. Prediction frequency, forecast horizon, market coverage, and firm visibility may therefore influence how much future information a model can access and use. However, existing studies use different models and experimental settings, making it difficult to isolate these factors.

The role of LLMs in the prediction pipeline may also matter. As discussed in Section~\ref{sec:financial_backtesting}, LLMs can either generate text embeddings for downstream prediction models or directly produce financial forecasts and trading decisions. Embedding-based approaches may be less affected by the direct recall of historical outcomes, as the final predictions are generated by separately trained models. Indeed, \citet{he2025chronologically} find that PIT and non-PIT embeddings can produce comparable financial performance.

For practitioners and researchers, the main takeaway is: violations of PIT constraints do not necessarily imply substantial look-ahead effects on financial predictive performance. The impact should therefore be evaluated on a case-by-case basis, using the detection and measurement methods reviewed in Section~\ref{sec:detection}, while accounting for differences in financial tasks, prediction settings, and the role of LLMs in the forecasting pipeline.


\subsection{PIT Models: How Can We Balance Temporal Validity and Predictive Capability?}

PIT models provide a principled approach to historical backtesting, but constructing and maintaining them presents substantial practical challenges. Historical training data are limited, particularly for earlier periods, making it difficult to achieve the capabilities of modern general-purpose LLMs. Moreover, long-horizon backtesting requires a series of PIT models with different historical cutoffs. Even within the same model family, differences in training data, random initialization, and optimization can introduce variation in model quality, making predictions across historical periods difficult to compare.

An important open question is how to train PIT models efficiently while maintaining consistency across historical periods. Constructing separate models for multiple historical cutoffs can be computationally expensive and introduce training variation \citep{rahimikia2024revisiting,he2025chronologically}. A promising alternative is to update models sequentially as new historical data become available, analogous to expanding-window estimation in financial forecasting. Existing techniques such as lifelong pretraining \citep{jin2022lifelong}, parameter-efficient adaptation (e.g., LoRA) \citep{hu2022lora}, and continual learning \citep{cossu2024continual} provide potential directions for constructing a sequence of PIT models without repeatedly training from scratch. These approaches may reduce computational costs and improve comparability across checkpoints, although maintaining previously learned capabilities remains an important challenge.
Future research should examine whether sequentially updated PIT models can maintain predictive capability, temporal validity, and stable performance across historical periods.

\subsection{Non-PIT Models: How Can We Reliably Measure and Mitigate Look-Ahead Bias?}

When PIT models are unavailable, practitioners and researchers often rely on existing pretrained LLMs for historical financial analysis. A central challenge is determining whether future knowledge materially affects their predictions and, if so, how to reduce its influence. Detection and mitigation are closely connected: without reliable measurement, it is difficult to evaluate whether a mitigation method works. Conversely, identifying how future information influences predictions may enable more targeted interventions.

An important open question is how to distinguish the influence of memorized future financial outcomes from general predictive and reasoning capabilities acquired during training. Memorizing future outcomes is harmful, while general predictive and reasoning capabilities are beneficial and should be preserved. However, this remains difficult in general LLM research because memorization and reasoning can interact \citep{magar-schwartz-2022-data,xiong2025memorization}. Existing detection methods provide only partial evidence. Direct recall probing can reveal whether historical outcomes are accessible to a model, while performance-based tests can examine whether such knowledge is associated with stronger predictions. However, neither can reliably isolate the contribution of memorized future outcomes from general predictive capabilities. Developing more reliable measurements could therefore enable more targeted and effective mitigation.

A promising direction is to jointly develop detection and mitigation methods. For example, controlled perturbations, contrastive decoding, and activation-level interventions could help identify and reduce the influence of future information \citep{levy2026caution,li2026fincad,merchant2026forecasting}. Rather than broadly removing model knowledge or  potentially useful financial information, future methods could target specific sources of temporal leakage while preserving legitimate predictive signals. 
Ultimately, the goal is not to establish PIT compliance through mitigation alone, but to develop reliable ways to assess and reduce look-ahead effects when using non-PIT LLMs.

\section{Conclusion}
\label{sec:conclusion}

This survey reviews look-ahead bias in financial LLM applications, covering point-in-time language models, mitigation strategies, and methods for detecting and measuring look-ahead effects. 
The main takeaway is that the impact of future information on financial predictive performance varies across tasks and models, while existing mitigation and detection methods remain inconsistent in their effectiveness and lack principled guarantees.
 We hope this survey serves as a quick reference for  practitioners and academic researchers seeking to understand and address look-ahead bias in LLM-based financial forecasting and backtesting.

\section*{Limitations}
This survey focuses on look-ahead bias in LLM-based financial forecasting and backtesting. It does not review other sources of bias in LLM-based financial applications. Moreover, existing studies differ substantially in their financial tasks, datasets, models, and evaluation settings, making direct comparisons difficult. Our survey is therefore primarily qualitative, and the effectiveness of different approaches should not be interpreted as generalizable across all financial applications.
\bibliography{references}

\appendix



\end{document}